\documentclass[journal, a4paper]{IEEEtran}

\usepackage{longtable}
\usepackage{lscape}
\usepackage{dblfloatfix}
\usepackage{graphicx}   % Written by David Carlisle and Sebastian Rahtz

\usepackage{url}        % Written by Donald Arseneau
\usepackage{amsmath}    % From the American Mathematical Society
\usepackage{siunitx}
\begin{document}

% Define document title and author
	\title{Development of a Catalog and Statistical Analysis of the Parameters of Decaying Kink Oscillations in Near-Limb Solar Coronal Loops for 2020–2024 Using ResNet-18}
	\author{A.B. Nechaeva, I.V. Zimovets, and I.N. Sharykin \\ Space Research Institute, Russian Academy of Sciences, Moscow, 117997 Russia \\ e-mail: nechaeva.workspace@gmail.com \\  Accepted for publication in Astronomy Reports, 2026. This is author-prepared English translation.}
	\maketitle

    %

% Write abstract here
\begin{abstract}
	Coronal loops on the Sun are large-scale structures (ranging in the major radius from a few Mm to hundreds of Mm) that are clearly visible in the extreme ultraviolet channels in solar corona. Decaying kink loop oscillations represent one of the most extensively studied phenomena in the solar corona, providing a means to estimate plasma and magnetic field parameters through coronal seismology. However, their detection traditionally requires labor-intensive manual analysis of observational data. This work addresses the tasks of creating a catalog of flare-associated decaying kink oscillations of near-limb solar coronal loops observed between May 2020 and June 2024 using computer vision techniques based on a ResNet-18 neural network and performing a statistical analysis of the detected events. The analysis was carried out using data from the Atmospheric Imaging Assembly (AIA) instrument on board the Solar Dynamics Observatory (SDO) in the 171 \AA \ channel. The oscillation recognition algorithm achieved an accuracy of approximately 0.82 on the test dataset. The trained model was applied to C-, M-, and X-class solar flares that occurred near the solar limb during 2020–2024. Following automated detection and subsequent visual verification, a final catalog containing 335 oscillation events was compiled. For each event, key parameters such as oscillation amplitude, period, damping time, and loop length were determined, together with additional information on oscillation characteristics useful for future studies employing the catalog. Information on associated coronal mass ejections (CMEs) is also provided, and an assessment is made of their potential role in exciting loop oscillations during the early stages of eruption in the lower corona. A statistical analysis of the oscillation parameters and their interrelationships was performed. The results obtained are consistent with previously published catalogs: (a) a linear relationship between oscillation period and loop length was confirmed; (b) the mean kink speed was estimated to be  1251 $\pm$ 40 km/s; and (c) the power-law dependence of the oscillation amplitude on the quality factor, $A \sim Q^{-0.67 \pm 0.19}$, was confirmed. The observations do not contradict the hypothesis that decaying loop oscillations are excited by the CME progenitors in the lower corona. However, the available data and the simplified kinematic models employed do not allow alternative excitation mechanisms to be ruled out.
\end{abstract}

% Each section begins with a \section{title} command
\section{INTRODUCTION}

Decaying kink oscillations of solar coronal loops were first detected using observations from the Transition Region and Coronal Explorer (TRACE) spacecraft in the extreme ultraviolet (EUV) range \cite{ashw,nak1}. The existence of kink oscillations as eigenmodes of a plasma cylinder embedded in a magnetic field, characterized by the azimuthal mode number $m=1$, was described in \cite{zai_step, roberts}. This phenomenon is one of the most extensively studied in the solar corona because, in addition to being an interesting physical phenomenon in its own right, it provides a means of estimating the local properties of plasma and magnetic fields in coronal loops \cite{nakariakov2021}.

With the launch of the Atmospheric Imaging Assembly aboard the Solar Dynamics Observatory (AIA/SDO) \cite{lemen}, the quantity and quality of available EUV data increased substantially, making it possible to refine the parameters of decaying oscillations estimated previously. The nearly continuous observation of the entire solar disk at sufficiently high spatial resolution (0.5'' for AIA/SDO) also enabled statistical studies of this phenomenon. The first extensive catalogue of kink oscillations of coronal loops, covering the first four years of AIA/SDO observations \cite{zimnak}, contains information on 169 individual loop oscillations. The same study \cite{zimnak} concluded that, in most cases, such oscillations are excited by displacements of the loop from its equilibrium position caused by eruptions in the lower corona. Subsequently, the catalogue was extended through 2019, and, in addition to the coordinates of the oscillating loop, the oscillation start time, and the onset time of the flare associated with the oscillation, information on the oscillation amplitude, period, damping time, and the length of the oscillating loop was included \cite{goddard,nechaeva}. These studies show that the characteristic periods of kink oscillations range from several minutes to approximately half an hour, while the observed amplitudes, which are affected by projection effects, range from 1 to 10 Mm. The lengths of oscillating loops range from tens to hundreds of Mm. Oscillations of shorter loops may remain undetected due to flare-region saturation and the temporal-resolution limitations of the instruments (12 s for each of the AIA/SDO extreme-ultraviolet channels), since, according to theory, the oscillation period is linearly scales with the loop length.

Within the assumption of the theory for a thin, homogeneous, straight cylinder, the period of the global kink mode $P$ and the loop length $L$ are related through the kink speed:
    
    \begin{equation} \label{eq1} 
P = \frac{2L}{C_k},
\end{equation}
while kink speed can be expressed in terms of the ratio of the plasma densities inside and outside the loop, $\xi=n_{i}/n_{e}$, and the internal Alfvén speed $C_{Ai}$ as follows:

    \begin{equation} \label{eq2} 
C_k = C_{Ai}\sqrt{\frac{2\xi}{\xi+1}}.
\end{equation}

Statistical study of parameters of kink oscillations and the relationships between them is important for understanding the physics behind processes and for numerical MHD modeling; see the review \cite{nakariakov2021}.

The aim of this work is to extend the existing catalogues of decaying kink oscillations of solar coronal loops \cite{goddard,nechaeva} up to 2024, covering the 25th solar cycle, with the use of a neural network based on ResNet-18, and to perform a statistical analysis of the oscillations identified near the solar limb during the period from 2020 to 2024.

\section{USED METHODS AND DATA}

Solar coronal loops are plasma structures observed in the corona, with their footpoints rooted in the chromosphere. These loops are best observed in the 171 \AA \ EUV channel. The AIA/SDO data used in this study are obtained in this wavelength range. The catalogues \cite{zimnak,goddard,nechaeva} were compiled manually through visual inspection using the Heliophysics Events Knowledgebase \cite{hek} and JHelioviewer \cite{jhelio}. This search method is rather time-consuming due to the need for manual event selection. Therefore, the natural next step is to develop an automated detection method for this task. In this work, we attempted to develop such a method using a neural network algorithm. Since decaying oscillations are associated with flares in solar active regions (ARs) in most cases (in the catalogue \cite{nechaeva}, only 8 out of 223 events were not associated with flares), the input data for the algorithm is a list of solar flares occurring during the period of interest. Next, using the SunPy library \cite{sunpy} for Python, four difference images of the Sun are generated, corresponding to 5, 10, 15, and 20 minutes after the flare onset time, as specified in the catalogue used in this study. This choice of time intervals is based on the fact that oscillations are typically observed within approximately half an hour after a flare. Thus, four time instances are selected at which these oscillations may potentially be detected.

Each image represents a square region measuring 800'' × 800'' and containing the AR of interest, with the pixel corresponding to the flare coordinates specified in the catalogue located at the centre of the image. The difference images are obtained by subtracting frame $n$ from frame $n+24$ s in the 171 \AA \ channel. Thus, only dynamic structures remain visible in the difference images, while the stationary background is zeroed out. The choice of a 24-second time interval is motivated by the fact that a loop can undergo a larger displacement within 24 seconds than within 12 seconds, while this interval remains much shorter than the oscillation period, which is on the order of minutes. Examples of such difference images are shown on the left-hand side of Fig. \ref{ex_table}: the upper panel shows an image containing oscillations (positive/anomalous example), while the lower panel shows an image without oscillations (negative/normal example). These difference images are then analysed using the machine learning algorithm described in the following subsection.

It is worth noting that previous studies have also explored the application of neural networks to this task \cite{belov}. However, the algorithms and input data used in that study differ from those employed in the present work. Furthermore, the neural network described in \cite{belov} has not yet been tested on a large number of real observational data, which makes it impossible to compare the two approaches in terms of their performance in detecting oscillations in real observational data containing various artefacts.

In this study, the XRT/Hinode flare catalogue \cite{XRT} is used due to its convenience. It should also be noted that only flares occurring near the solar limb (R $\geq$ 800 arcsec) were considered in this study. This restriction made it possible to reduce the number of noise artefacts in the difference images arising from solar plasma motions. The detection of decaying coronal loop oscillations associated with flares of all classes occurring not only near the solar limb but also on the solar disk represents a considerably more complex and time-consuming task, which is beyond the scope of this work. Nevertheless, the present study can be regarded as a methodological foundation for addressing this problem in terms of developing machine-learning approaches to event detection and improving image preprocessing algorithms for reducing noise levels and increasing detection accuracy.

\subsection{Application of ResNet-18}

The image classification task is performed using the ResNet-18 convolutional neural network \cite{res_learn}, which consists of 18 layers and is pre-trained on the ImageNet dataset \cite{image_net}. This architecture is one of the most widely used models in computer vision, with its main feature being the residual learning mechanism. In conventional deep neural networks, increasing the number of layers often leads to a deterioration in training performance due to the vanishing gradient problem and accuracy degradation. The ResNet architecture addresses this issue by introducing residual connections that enable direct information flow between layers. Let $x$ denote the input to a network block. In a conventional architecture, the block performs a mapping $H(x)$. In ResNet, however, the block learns the residual mapping $F(x) = H(x) - x$, so that its output is given by $F(x) + x$. Thus, the block learns not the entire transformation of the input representation, but rather a correction to the original signal. This architecture facilitates gradient propagation during backpropagation and significantly improves the training stability of deep models.

\begin{figure*}[!hbt]
    \centering
      \includegraphics[width=0.7\textwidth]{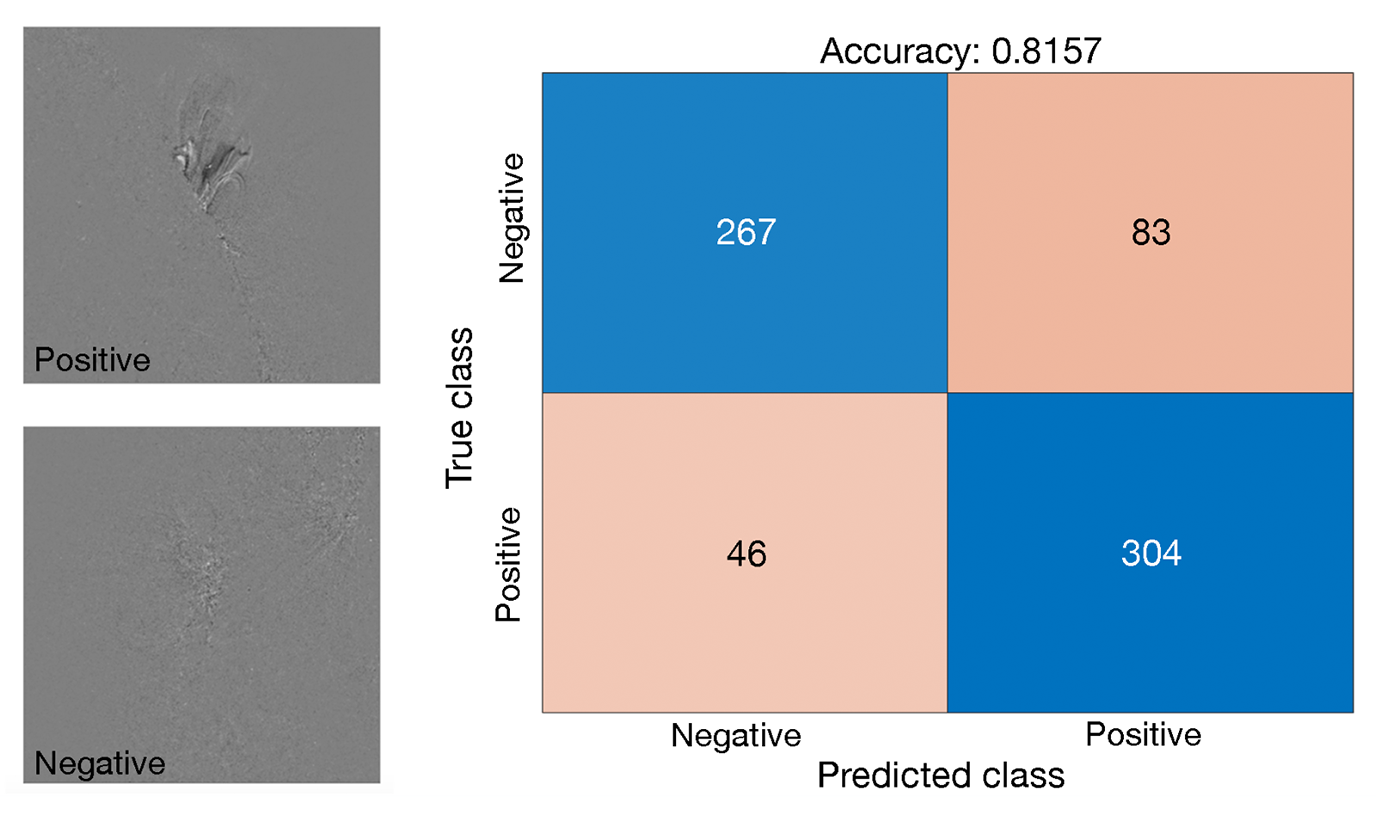}
      \caption{Left: Examples of difference images in the 171 \AA \ AIA/SDO channel used for training the algorithm. The upper image shows coronal loop oscillations, while the lower image shows an example in which no oscillations are observed. Right: Confusion matrix showing the results of the algorithm evaluation on 750 test images. The method achieved an accuracy of approximately 82\%.}
      \label{ex_table}
\end{figure*}

Anomaly detection in the resulting feature space is performed using Patch Distribution Modelling (PaDiM) \cite{padim}, which models the distribution of features extracted from normal data and determines the extent to which new images deviate from this distribution. Since a pre-trained network is used in this study, the detection algorithm is based on the statistical model implemented in PaDiM. PaDiM is trained exclusively on normal images, without using any anomalous examples. Once feature vectors have been extracted from these images, a multivariate Gaussian distribution is estimated. This distribution describes which features are characteristic of normal images.

During the calibration stage, both normal and anomalous images are used. Features are again extracted from each image using ResNet-18, and the deviation of these features from the previously estimated normal distribution is then calculated. The higher the resulting value, the greater the deviation of the corresponding image region from the norm. Based on these values, an anomaly map is generated, representing the regions where the greatest deviations from the normal feature distribution are observed. An anomaly score (hereafter referred to as AS) is also calculated, and a threshold value is statistically determined. Images with AS exceeding this threshold are classified as anomalous, indicating the presence of the oscillations of interest. Finally, the algorithm is tested on both normal and anomalous data, and its accuracy is calculated based on the results obtained during the training and calibration stages.

As described above, the algorithm is trained and tested using negative (normal) images, which show no signs of loop oscillations, and positive (anomalous) images, in which such features are present. Examples of these images are shown on the left-hand side of Fig. \ref{ex_table}. The anomalous images were obtained from the existing catalogue \cite{nechaeva}, whereas the normal images were generated using C-, M-, and X-class flares observed between 2010 and 2014, for which no oscillations had been detected. The same image-generation procedure was applied to these flares.

Each image also underwent some preprocessing to reduce noise, involving image smoothing and brightness normalisation. First, each AIA/SDO image was normalised by its exposure time. Thus, the difference image was calculated as follows: the exposure-time-normalised second image minus the exposure-time-normalised first image. Next, pixels with anomalously high brightness (associated with flares or image artefacts) were set to zero. The same threshold was applied to all images, determined from the brightness histograms of the images. In this study, the threshold was set to $\pm 180$ DN (digital numbers): pixels with brightness values above +180 or below -180 were set to zero. This helps remove pixels with anomalous brightness that could otherwise be interpreted by the algorithm as useful image anomalies of the kind we aim to detect. Finally, the images were smoothed using a Gaussian filter with a standard deviation of 1 pixel. This further reduces image artefacts while preserving the structures of interest.

A total of 540 normal images were used for training, 300 normal and 300 anomalous images for calibration, and 350 normal and 350 anomalous images for testing. These datasets were mutually exclusive, with no overlap between them. The algorithm achieved a good accuracy of approximately 0.82 on the test dataset. The confusion matrix showing the algorithm's performance on the test dataset is presented in Fig. \ref{ex_table}. Accuracy is defined here as the ratio of correctly classified events (true positives and true negatives) to the total number of events. In this case, it is calculated as $(267+304)/700 \approx 0.82$. To estimate the uncertainty in the detection accuracy, we ran the algorithm five times using the same training, calibration and test set sizes, but randomly redistributed the images between the subsets in each run. This allowed us to assess the algorithm's robustness to changes in the dataset composition. We obtained an accuracy of $0.818 \pm 0.014$; however, throughout the remainder of this paper, we will refer to the accuracy as 0.82. Further evidence of the algorithm's robustness and the sufficiency of the training dataset is provided by the fact that reducing the size of the training dataset by 5\%, 10\% and 15\% did not affect the accuracy.

\begin{figure*}[!hbt]
    \centering
      \includegraphics[width=0.7\textwidth]{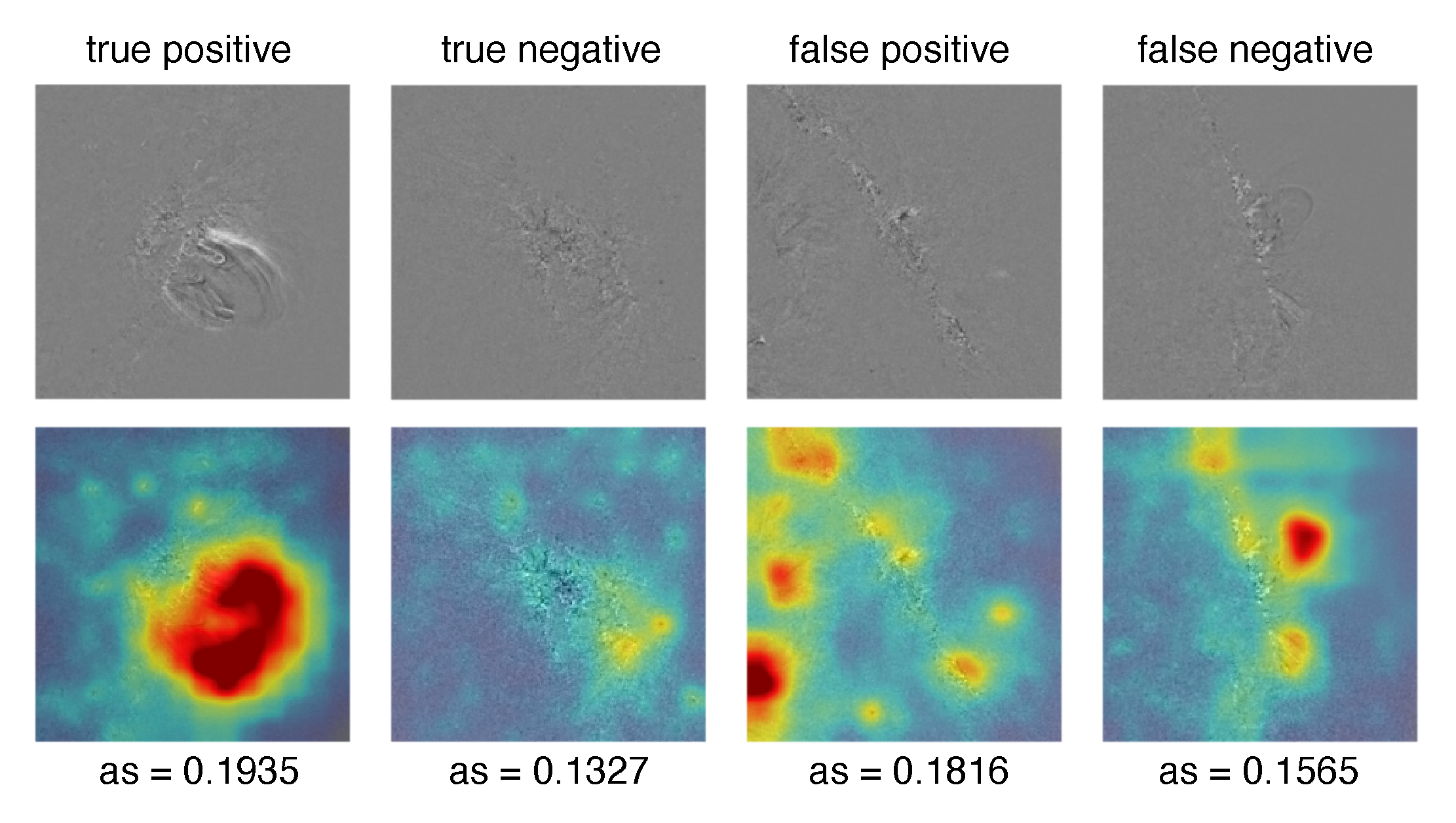}
      \caption{Examples of difference images from the test dataset, their corresponding classification labels, and the associated anomaly heatmaps: true positive -- an image with oscillations in which they were successfully detected; true negative -- an image without oscillations in which none were detected; false positive -- an image without oscillations that was incorrectly classified by the algorithm as containing oscillations due to image artefacts; false negative -- an image containing oscillations in which they were not detected. The corresponding anomaly scores (AS), on the basis of which the images are classified as anomalous or normal, are also shown below each image. The threshold for classifying an image as anomalous is 0.1628.}
      \label{heatmaps}
\end{figure*}

Naturally, both false-positive and false-negative classifications occur. Examples of these cases, together with the corresponding anomaly score distribution maps, are shown in Fig. \ref{heatmaps}. The figure presents the difference images and the anomaly score maps obtained from them, with the anomaly detection threshold set to AS = 0.1628. Nevertheless, we consider the accuracy of 82\% sufficient for the purposes of this study, since image artefacts, such as brightenings of the background solar plasma, can also be interpreted by the algorithm as anomalies. Furthermore, only false-negative classifications pose a problem for the subsequent analysis, since false positives will be excluded during the further data processing in any case. In contrast, false negatives may result in genuine oscillation events being missed. However, false negatives accounted for only 6\% of the test dataset. Of course, it should be noted that the number of available images is limited. Future studies should therefore employ a larger dataset, expanded either by including entirely new events or through data augmentation, which was not performed in the present study.

\subsection{Search for New Events}

As the next step, the trained and calibrated neural network was applied to search for new events. For this purpose, the Hinode/XRT flare catalogue was used. Flares of classes C, M and X that occurred near the solar limb between 2020 and 2024 were selected for analysis. Four difference images were generated for each flare, resulting in a total of 2666 C-class flares and 385 M- and X-class flares being investigated. After analysing these images using the described computer vision method, 1014 C-class flares and 282 M- and X-class flares were selected, thus reducing the initial sample by almost a factor of two. However, the selected events still included a considerable number of false positives caused by image artefacts, including plasma ejections, which the algorithm also identified as the anomalies of interest, and loops that exhibited changes in brightness but remained stationary. 

Following manual inspection of the selected flares, the final catalogue comprised 129 C-class flares and 72 M- and X-class flares, which is approximately five times fewer than the number of events identified by the neural network at the initial stage. A statistical analysis of the decaying oscillations of solar coronal loops detected in the vicinity of these flares was then performed.

\section{STATISTICAL ANALYSIS OF THE FOUND OSCILLATIONS}

\begin{figure*}[!b]
    \centering
      \includegraphics[width=0.7\textwidth]{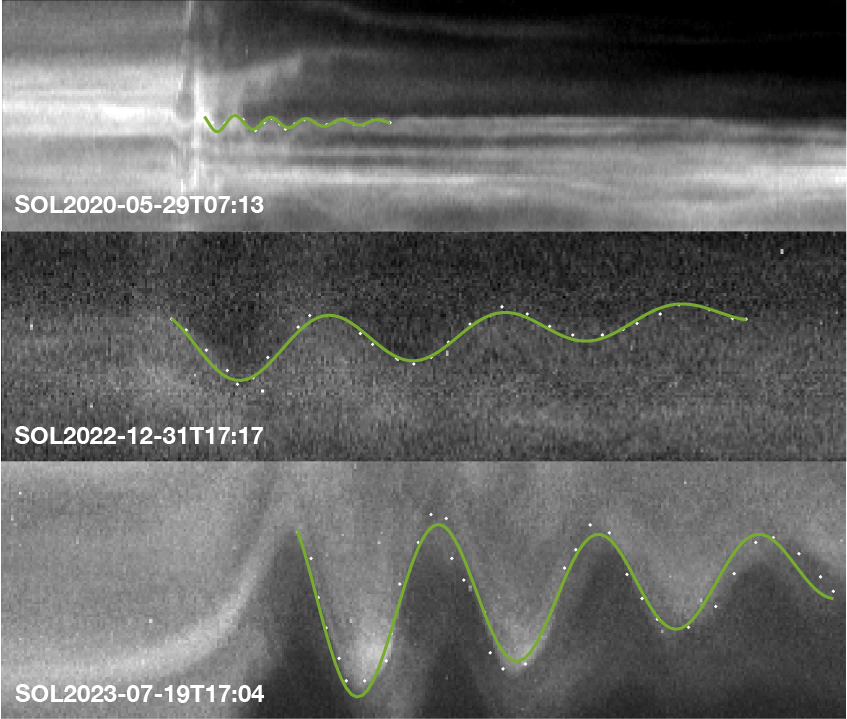}
      \caption{Examples of time–distance maps for three different oscillation events, together with the damped sinusoidal fits. The manually selected pixels used for fitting are shown as white dots, while the fitted curves are shown in green. In the bottom panel, a possible increase in the oscillation period is observed during the last visible oscillation cycles for the event associated with the SOL2023-07-19T14:04 flare.}
      \label{pic_examples}
\end{figure*}

For each of the 201 flares in which the presence of oscillations had been verified, the oscillating loops were identified by visual inspection. In some events, a single loop was observed, whereas in others, several loops were present. For each loop, time–distance maps were constructed using the PyQtGraph library \cite{pyqt} for Python, based on AIA/SDO data with a 12-second cadence over the time interval $[t-5; t+60]$ min, where $t$ denotes the flare start time. Examples of these maps are shown in Fig. \ref{pic_examples}. The method used to construct these maps is as follows. For each active region, a spatial slit is selected that most clearly shows the oscillatory motion for the tracking. The temporal evolution of the plasma emission intensity along this slit is then obtained. This produces an image representing a cross-section of the three-dimensional data cube. In Fig. \ref{pic_examples}, the x-axis represents time, while the y-axis represents the distance along the selected slit. When slit is perpendicular to the loop, the oscillatory motion of the loop, if present, is most clearly visible in the resulting time–distance maps.

Next, the oscillatory pattern is manually traced on each time–distance map (white pixels in Fig. \ref{pic_examples}). First, the resulting set of datapoints is fitted with a power-law trend, $y = a \cdot x^b + c$, to remove the background motion of the loop itself or any apparent displacement arising from the slit not being perfectly perpendicular to the loop. Subtracting this trend yields a damped sinusoidal signal, which is then fitted using the following equation:

    \begin{equation} \label{eq3} 
y = a \cdot \sin (2 \pi t/P + \phi) \cdot e^{- t / \tau},
\end{equation}
where the parameters of interest are $P$, the oscillation period, and $\tau$, the damping time. To estimate the amplitude $A$, the first few oscillation cycles are fitted with an undamped sinusoidal function:

    \begin{equation} \label{eq4} 
y = A/2 \cdot \sin (2 \pi t/P + \phi).
\end{equation}

It should also be noted that the damping time $\tau$ cannot always be determined, either due to the small number of observable oscillation cycles or because the fitting algorithm fails to converge, possibly as a result of deviations from an exponential damping profile. Furthermore, the derived oscillation amplitude $A$ should be regarded as a lower limit on the true amplitude due to projection effects.

Thus, three oscillation parameters are determined for each event, together with their measurement uncertainties, and subsequently included in the final catalogue. In addition to these parameters, the length of the analysed loop, $L$, is also estimated. For this purpose, the loop is approximated by a semicircle, and its length is determined either from the known radius (the distance between the loop apex and the midpoint between its footpoints) or from the known diameter (the distance between the two footpoints). The choice of approximation depends on the viewing angle of the particular loop, with preference given to the method that minimises projection effects. It should be noted that, in either case, the estimated loop length is subject to uncertainties arising from projection effects along the line of sight, as well as possible deviations of the loop shape from a semicircle. These uncertainties cannot be quantified in the absence of stereoscopic observations of each individual loop. Therefore, they are not included in the catalogue, but should be taken into account when interpreting the results. The uncertainty associated with determining the loop radius or diameter is approximately 10–20 Mm for each loop, as demonstrated in \cite{nechaeva}, and is not included in the final catalogue.

\begin{figure*}[!ht]
    \centering
      \includegraphics[width=0.85\textwidth]{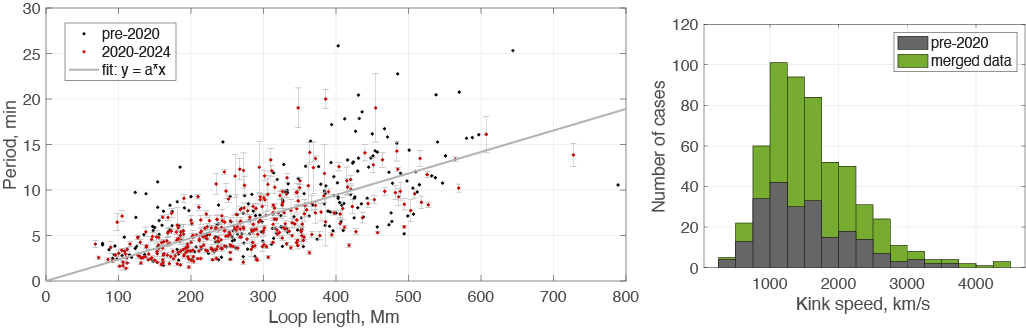}
      \caption{Left: Relationship between the periods of decaying kink oscillations and the lengths of the oscillating loops, based on the results from the two catalogues. Black points represent the data taken from \cite{nechaeva}, while red points, with their corresponding measurement uncertainties, represent the data obtained in the present study. The grey line shows a linear fit to the data distribution using the function $y = ax$. Right: Histograms of the kink speed distributions, $C_k = 2L/P$, for the two datasets. The previous catalogue data \cite{nechaeva} are shown in grey, while the combined data from \cite{nechaeva} and the present study are shown in green.}
      \label{P_L_plot}
\end{figure*}

Additionally, the catalogue includes information on the onset time of oscillations relative to the flare start time ($\delta t$). It also provides the number of observable oscillation cycles (OOC), which may be useful for selecting events for studies of the damping behaviour (see the review by \cite{nakariakov2021}), as well as the oscillation period behaviour (OPB). In some cases, a noticeable increase or decrease in the oscillation period can be observed over the analysed time interval. This is indicated in the catalogue as follows: 0 -- no change in the period; +1 -- an increase in the period; -1 -- a decrease in the period; $\pm$1 -- both an increase and a decrease are observed. Only cases in which the period change exceeded 10\% over the duration of the tracked oscillation were taken into account. Such variations in the oscillation period may be associated with changes in either the loop length $L$ or the kink speed $C_k$, according to Eq. \ref{eq1}. This phenomenon requires further investigation, which is beyond the scope of the present study, but nevertheless represents an interesting topic for discussion.

To investigate the relationship between the oscillations and coronal mass ejections (CMEs), we included information on the onset time of the CME associated with the flare relative to the flare start time ($\Delta t$), its linear speed ($v$), its non-linear speed at the final observed height ($v_2$), and its acceleration ($a$). A CME was considered to be associated with the flare under investigation, and consequently with the corresponding oscillation, if its onset time was within 1.5 hours of the flare start time and its position angle (PA) was within $\pm 30^\circ$ of the flare location. The CME data were obtained from the SOHO LASCO CME catalogue \cite{lasco, yashiro}.

\section{RESULTS}

A total of 335 oscillation events found between 29 May 2020 and 25 June 2024 were included in the final catalogue. The complete catalogue is presented in Table I. It contains the following information for each oscillating loop and its associated flare: the flare start time and class; the loop number (LN), as oscillations in more than one loop within an active region are clearly observed in some flares; the oscillation onset time relative to the flare start time ($\delta t$); the helioprojective coordinates of the endpoints of the analysed slit; the projected oscillation amplitude ($A$) and its uncertainty; the oscillation period ($P$) and its uncertainty; the damping time ($\tau$) and its uncertainty, where these could be determined; the loop length ($L$); the number of observable oscillation cycles (OOC); and the oscillation period behaviour (OPB).

\subsection{Statistics of Oscillation Parameters}

The left panel of Fig. \ref{P_L_plot} shows the relationship between the oscillation period and loop length for the combined results covering the period from 2014 to 2024. The new data obtained in the present study are shown in red. A linear fit to the data distribution (grey line) was used to estimate the mean kink speed, resulting in $C_k = 1251 \pm 40$ km s$^{-1}$ (compared with the estimate of $1382 \pm 52$ km s$^{-1}$ reported in \cite{nechaeva}). The right panel of the same figure shows histograms of the kink speed distribution: the combined catalogues are shown in green, while the previous catalogue is shown in grey. The results are in good visual agreement and were obtained using the same methods. To verify whether the two catalogues could be treated as a single dataset, a Kolmogorov–Smirnov test was performed for each of the parameters considered. At a significance level of 1\%, the test did not reject the null hypothesis that the data samples were drawn from the same continuous distribution for any of the parameters. We therefore consider the parameters obtained from both catalogues to belong to the same statistical population and suitable for joint analysis.

\begin{figure*}[!ht]
    \centering
      \includegraphics[width=0.7\textwidth]{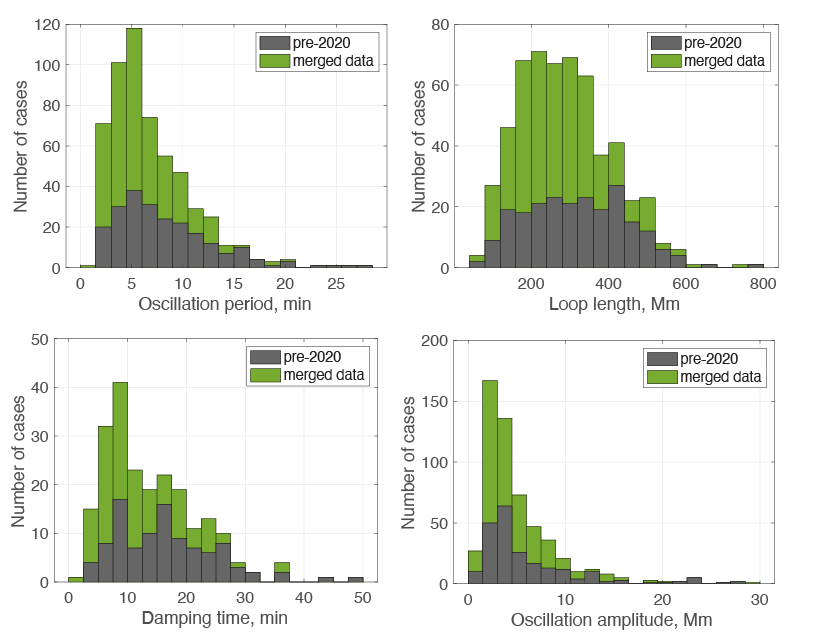}
      \caption{Histograms showing the distributions of the oscillation parameters studied: top left -- oscillation period; top right -- oscillating loop length; bottom left -- exponential damping time; bottom right -- oscillation amplitude. The data from the catalogue \cite{nechaeva} are shown in grey, while the combined data from \cite{nechaeva} and the present study are shown in green.}
      \label{histograms}
\end{figure*}

For a clearer representation of the parameters, their distributions are shown in Fig. \ref{histograms}. The histograms illustrate the distributions of the oscillation period, loop length, damping time and oscillation amplitude. The combined catalogue data are shown in green, while the previous catalogue data are shown in grey. Overall, the distributions exhibit shapes broadly resembling normal distributions. The loop length distribution for the two datasets is particularly well described by a normal distribution, with $R^2 = 0.96$, a mean value of 291 Mm and a standard deviation of 179 Mm. For the oscillation period and amplitude, only the right-hand sides of the distributions were considered, and both can also be described by normal distributions ($R^2 > 0.9$ for both). The left-hand sides, however, cannot be described by normal distributions due to observational limitations. In particular, shorter periods, corresponding to shorter loops, are more difficult to detect with the AIA/SDO instrument used in this study. Shorter-period oscillations can be observed more effectively with the Extreme Ultraviolet Imager (EUI) aboard Solar Orbiter, owing to its higher spatial resolution near perihelion \cite{dong}. Similarly, oscillations with smaller amplitudes are not readily detectable due to instrumental limitations. Their detection may be improved using methods that enhance oscillation amplitudes, such as Motion Magnification \cite{mm}, although this is beyond the scope of the present study. The right-hand side of the damping time distribution (i.e. the region to the right of the peak) is also reasonably well described by a normal distribution ($R^2 > 0.9$), whereas the left-hand side contains relatively few data points. This can be attributed, firstly, to the limited number of available measurements: only 218 out of 558 events have an estimated damping time. Secondly, this may be related to the difficulty the fitting algorithm has in reliably estimating short damping times. Such measurements were therefore excluded from the catalogue due to their large uncertainties. Obtaining more accurate damping time estimates for the catalogue requires a more sophisticated, potentially non-linear algorithm for fitting the oscillation profile, as well as consideration of possible deviations from exponential damping. This issue warrants a separate investigation.

\begin{figure*}[!ht]
    \centering
      \includegraphics[width=0.7\textwidth]{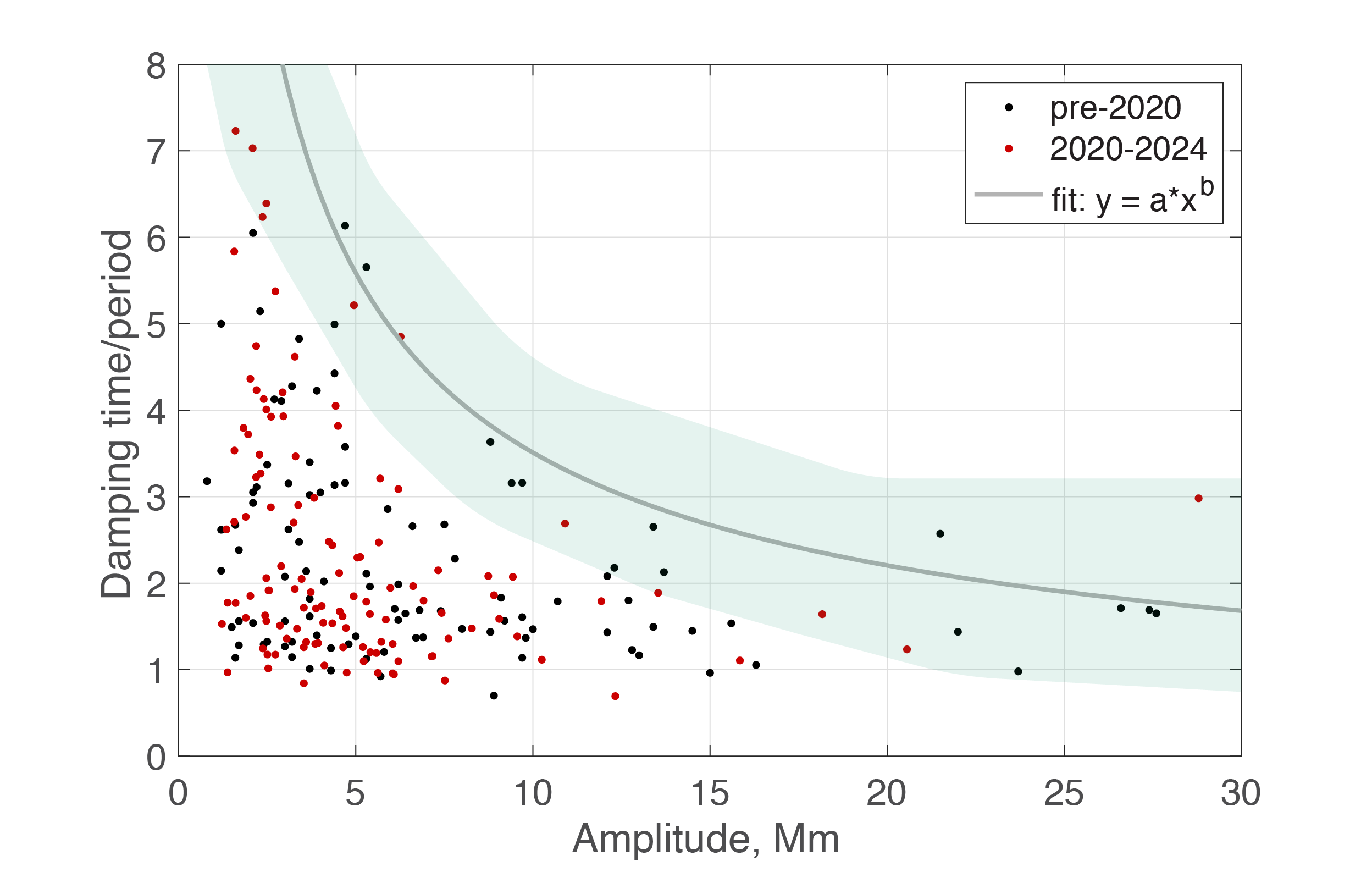}
      \caption{Relationship between the oscillation quality factor (damping time divided by oscillation period) and amplitude, based on the results from the two catalogues. Black points represent the data taken from \cite{nechaeva}, while red points represent the data obtained in the present study. The grey line shows a power-law fit, $y = ax^b$, to the upper envelope of the data distribution. The data points used for this fit are highlighted by the pale green region.}
      \label{QA_plot}
\end{figure*}

Additionally, a plot showing the relationship between the oscillation quality factor and amplitude was constructed and is presented in Fig. \ref{QA_plot}. Here, the quality factor is defined as the ratio of the damping time to the oscillation period. Since projection effects may cause the observed amplitude to be lower than its true value, it is reasonable to consider the upper envelope of the data distribution when investigating the relationship between these parameters. Thus, by fitting the upper envelope of the data with a power-law function, we obtain the following relationship between the oscillation amplitude and quality factor: $A \sim Q^{-0.67 \pm 0.19}$. The data points used for the fit are highlighted by the pale green region in Fig. \ref{QA_plot}. The fitting was performed using the least-squares method. The result is consistent with that obtained in \cite{nechaeva}, namely $A \sim Q^{-0.68 \pm 0.13}$, and may serve as a reference relationship between oscillation parameters for theoretical and numerical models of this phenomenon \cite{aq}.

\subsection{Relationship Between CME and Decaying Oscillations}

In this study, we consider only limb events, which is favourable for CME observations in terms of minimising projection effects. CMEs associated with the flares in which loop oscillations were detected were identified. Associated CMEs were found for 61.5\% of the oscillation events, or 59.2\% of the flares (as a single flare may be associated with several oscillation events). In the study by \cite{zimnak}, which investigates the excitation mechanisms of decaying kink oscillations, CMEs were associated with 76\% of the events, yielding a comparable result. The list of identified CMEs is presented in Table II. It includes the time of the associated CME appearance relative to the flare start time ($\Delta t$), its linear speed ($v$), non-linear speed at the final observed height ($v_2$), acceleration ($a$), assuming constant acceleration, and the initial ($r_1$) and final ($r_2$) heights at which the CME was observed, according to the SOHO LASCO catalogue.

In the study by \cite{zimnak}, arguments are presented in favour of the hypothesis that decaying kink oscillations are most commonly excited by eruptive processes originating in active regions. These include erupting prominences and plasma ejections (jets, surges, flux ropes, etc.), which may or may not give rise to CMEs, depending on whether the erupting structure reaches the height of the coronagraph's field-of-view boundary. To indirectly test this hypothesis using our substantially larger sample of events (approximately six times larger), we investigated the relationship between CME speeds and the time elapsed between the excitation of the oscillation and the initial appearance of the CME in the LASCO field of view, defined as $dt_{CME} = \Delta t-\delta t$, where $\Delta t$ is the CME onset time relative to the flare start time and $\delta t$ is the oscillation onset time relative to the flare start time. The linear CME speed, $v$, ranges from 92 to 2852 km s$^{-1}$, with a mean value of 641 km s$^{-1}$ and a standard deviation of 488 km s$^{-1}$. The non-linear speed at the highest observed point, $v_2$, ranges from 52 to 2534 km s$^{-1}$, with a mean value of 601 km s$^{-1}$ and a standard deviation of 466 km s$^{-1}$.

\begin{figure*}[!t]
    \centering
      \includegraphics[width=0.85\textwidth]{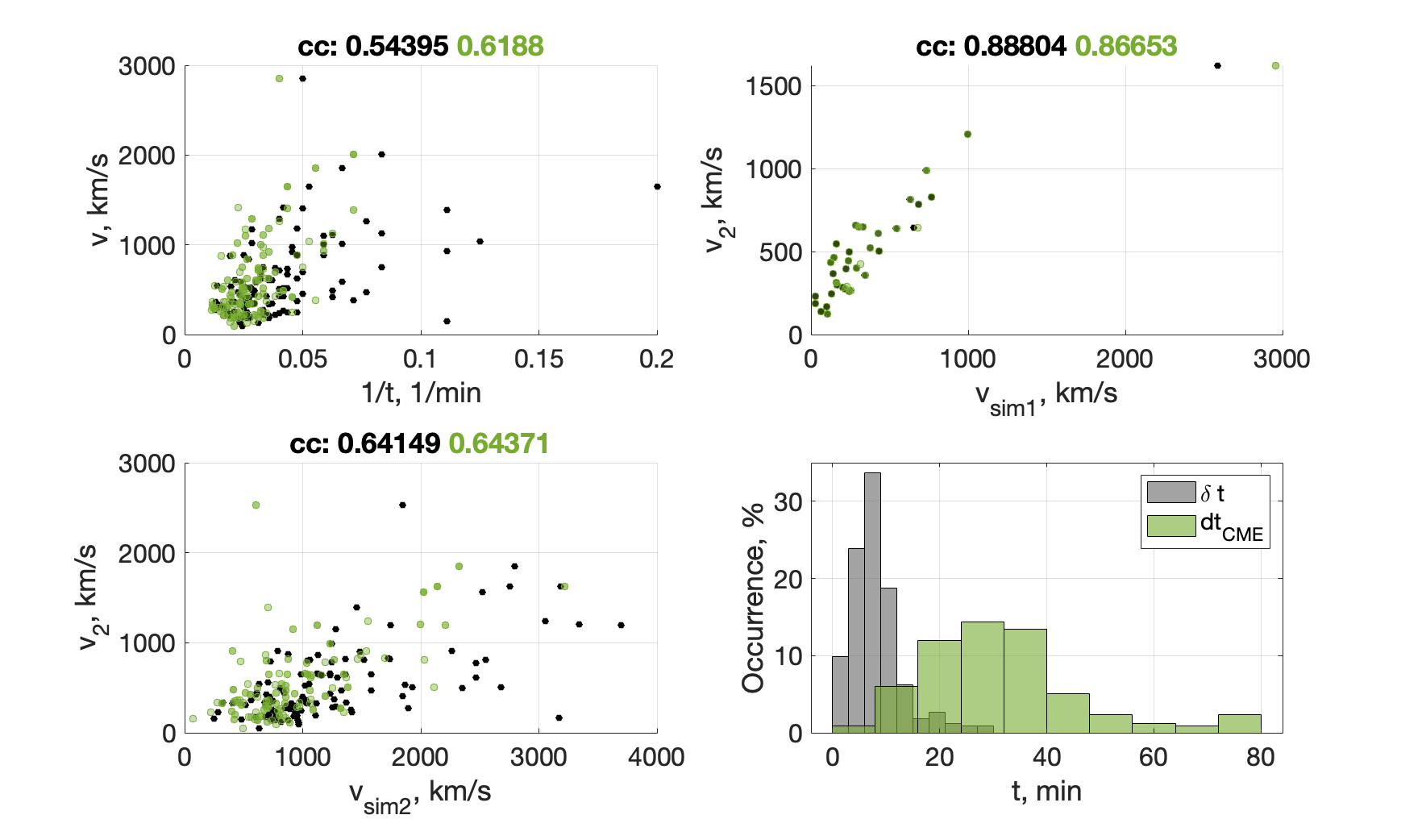}
      \caption{Plots showing the relationship between the actual measured CME speeds and the model assumptions (subsection IV B). Black points represent the speeds calculated using the time interval between the onset of the oscillations and the first observation of the CME by SOHO/LASCO, \(dt_{CME}\), while green points represent those calculated using the time interval between the flare onset and the CME onset, \(\Delta t\). The upper-left panel shows the linear case, the upper-right panel shows accelerated motion with zero initial velocity, and the lower-left panel shows accelerated motion with non-zero initial velocity. The correlation coefficients, \(cc\), are given in the panel titles in the corresponding colours. The lower-right panel shows histograms of the \(dt_{CME}\) distribution (green) and \(\delta t\) (grey), where \(\delta t\) is the time between the flare onset and the onset of the oscillations.}
      \label{cme_plots}
\end{figure*}

To a first approximation, we examined the relationship between the linear CME velocity $v$ and $1/dt_{CME}$. The correlation coefficient between these quantities is 0.54. The corresponding plot is shown in the upper-left panel of Fig. \ref{cme_plots}, with black dots. As a second approximation, we considered the non-linear CME velocity at the end of the observation period $v_2$. Since in this case we assume uniformly accelerated motion with constant acceleration $a$, the relationship between $v_2$ and $dt_{CME}$, assuming zero initial CME velocity at the time of excitation of the oscillations, should be as follows:

    \begin{equation} \label{eq5} 
v_2^2 \sim v_{sim1}^2 = a^2 dt^2_{CME} + 2a(r_2-r_1),
\end{equation}
where $r_1$ and $r_2$ are the heights of the first and last CME observations in the SOHO/LASCO data, respectively, i.e. $t(r_1) = \Delta t$ and $v(r_2) = v_2$.

The correlation coefficient between these quantities is now $cc=0.89$. The corresponding scatter plot is shown in the upper-right panel of Fig. \ref{cme_plots}, with black dots. However, this approximation is limited by the fact that only cases with positive acceleration can be considered, so that the velocity $v_{sim1}$ remains positive. To account for all the data, we need to assume a non-zero initial velocity. In this case, the equations of motion reduce to the following:

    \begin{equation} \label{eq67} 
    \begin{split}
v_2 \sim v_{sim2} = \sqrt{v_0^2 + 2ar_2}, \\
v_0 = \frac{r_1}{dt_{CME}} + \frac{adt_{CME}}{2}.
\end{split}
\end{equation}

The correlation coefficient is now lower, 0.64. The corresponding plots are shown in the lower-left panel of Fig. \ref{cme_plots}, with black dots. Additionally, each panel shows the velocities obtained using $\Delta t$ instead of $dt_{CME}$, plotted as green dots. Here, $\Delta t$ is the time from the flare onset to the CME detection, rather than from the onset of the oscillations to the CME detection, and is therefore shorter.

Thus, the correlation coefficients for the velocities calculated using $dt_{CME}$ and $\Delta t$ are very similar. Consequently, we cannot draw an unambiguous conclusion from these data as to whether the oscillations are excited by the CME progenitor in the low corona or by flare-related processes. This is partly because the resulting velocities are very similar in magnitude, since the oscillations are excited almost immediately after the flare. In particular, the mean time interval between the flare onset and the onset of the oscillations, $\delta t$, is 7.7 minutes (see the histograms of the $\delta t$ and $dt_{CME}$ distributions in the lower-right panel of Fig. \ref{cme_plots}). Investigating the excitation mechanism of these oscillations requires a more detailed and comprehensive study using AR observations in different wavelengths. It is also worth noting that the highest correlation is obtained for the model of accelerated CME motion with zero initial velocity (correlation coefficients of 0.89 and 0.87).

There are two main concepts for the excitation of decaying kink oscillations: (1) excitation by CME progenitors at low altitudes (LCE -- lower coronal eruptions/ejections; see \cite{zimnak}) and (2) excitation of coronal loops as a result of processes accompanying solar flares (magnetic reconnection, magnetic implosion and shock waves). We estimated CME velocities within the framework of the hypothesis that CMEs act as triggers for loop oscillations during their initial development in the low corona (up to several hundred megametres or a fraction of the solar radius). Supporting this hypothesis is the study by \cite{zimnak}, which shows that in 55 out of 58 events (95\%), kink oscillations were excited by the mechanical displacement of loops from their equilibrium positions by a nearby passing eruptive plasma structure (a flux rope, a system of loops or a plasma flow) -- LCE. This mechanism explains the dominance of horizontal polarisation in the observed oscillations.

Another proposed excitation mechanism involves vortex shedding \cite{vortex}. According to this model, when a CME generates a vertical plasma flow around a coronal loop, vortices are periodically shed from opposite sides of the loop. This produces a periodic horizontal force that can drive the loop oscillations, particularly when it is in resonance with the loop's natural frequency. On the other hand, it has traditionally been assumed that a flare generates a fast magnetoacoustic shock wave which, propagating away from the flare site, impacts nearby loops and excites their oscillations \cite{hudson}. Both the study by \cite{zimnak} and that by \cite{hudson} found that approximately 40\% of the oscillation events were associated with type II radio bursts. This indirectly suggests that, in some cases, the oscillations may be excited by a propagating flare-generated wave. The excitation of oscillations may also be explained as a response to the reduction in the magnetic energy of an active region as a result of a flare \cite{russell}. When a flare removes energy from the corona, the surrounding magnetic field collapses (magnetic implosion), creating a partial magnetic vacuum. This shifts the equilibrium positions of nearby loops, causing them to move towards the site of energy release and subsequently oscillate around their new equilibrium positions due to inertia. This concept also provides an interpretation of the observed contraction of high-altitude loops prior to the onset of oscillations.

Our estimates do not allow us to determine conclusively which of the oscillation drivers is more likely or which scenario actually takes place. First, addressing this question requires a multi-channel (multi-temperature) investigation of plasma behaviour in the vicinity of flaring loops, with high spatial and temporal resolution. In the present study, however, we have limited our analysis to observations in a single AIA/SDO channel, 171 \AA, and the standard information provided by the SOHO/LASCO CME catalogue. Second, the models used in our analysis are themselves crude approximations of CME kinematics. Based on the SOHO/LASCO catalogue, we assumed constant CME acceleration. However, the kinematic evolution of a CME is generally described by a three-phase scenario comprising a slow-rise phase, a main-acceleration phase, and a propagation phase, during which the speed changes only slowly \cite{zhang}. CME acceleration is not constant and typically reaches its maximum at heights below 2$R_\odot$ \cite{temmer}, outside the fields of view of SOHO/LASCO C2 and C3. Nevertheless, we considered it worthwhile to revisit the question of the mechanisms responsible for exciting decaying oscillations of coronal loops, as answering it is important for a comprehensive understanding of the physics of this phenomenon. The presence of correlations between the onset time of loop oscillations and the estimated time of a possible CME onset in the low corona points to a potentially important role of CMEs in the early stages of an eruption in exciting these oscillations. However, the complex CME kinematic profile in the corona at heights up to $(2-3)R_{\odot}$, for which direct observations were not considered in our study, may weaken the correlations estimated using the simplified models adopted here. Furthermore, we note that 38.5\% of the identified oscillation events were not associated with any CME in the SOHO/LASCO data. This may be because the LCE in these events did not reach the lower boundary of the SOHO/LASCO C2 field of view and was therefore not observed as a fully developed CME. Our catalogue provides an opportunity to investigate this question in greater detail in future studies, by incorporating multi-wavelength coronal observations at lower heights.

We additionally examined the relationships between CME parameters (speed and acceleration) and the oscillation parameters $P$, $L$, and $A$. The correlation coefficients for all pairs of parameters did not exceed 0.2, indicating no significant correlations between the CME and loop oscillation parameters considered. This result was expected, since decaying kink oscillations are natural modes of oscillation of coronal loops, determined primarily by the properties of the loops themselves rather than by the trigger (see Equation \ref{eq1}). However, the question of which specific physical parameters determine the initial oscillation amplitude requires further investigation.

\section{CONCLUSION}

The main result of this study is an extended catalogue of decaying oscillations of solar coronal loops, covering the period up to and including 2024. The catalogue now spans more than one complete 11-year solar cycle (2010–2024). Each identified oscillation event has been entered into the catalogue together with its associated flare (including the flare start time and class), the associated CME (including its onset time relative to the flare, linear and quadratic speeds, acceleration, and heights at its first appearance and final observation in the SOHO/LASCO field of view), the coordinates of the analysed slit, and the oscillation parameters. In total, the final catalogue contains 335 new oscillation events, more than doubling the size of the combined catalogue to 558 events. The new part of the catalogue is presented in Table I, while Table II provides information on the CMEs associated with the flares considered in this study and their parameters.

The accuracy of the method applied in this study was approximately 81.6\% on the test dataset. Its accuracy was substantially lower when applied to real data, owing to various image artefacts. However, the accuracy achieved on the test dataset can be compared with that reported for the test dataset in \cite{belov}. That study employs a CNN–LSTM model combining a convolutional neural network with a long short-term memory network, achieving an accuracy of 83.7\%. The performance of the two methods is therefore comparable. Further testing is needed to establish how effectively each method identifies artefacts in real data, since the study by \cite{belov} did not address the processing of large volumes of real observations or the compilation of a catalogue.

The usefulness of the proposed method can also be evaluated by comparing the completeness of the previous and new catalogues. The catalogue presented in \cite{nechaeva} contains 223 events identified over the entire 24th solar cycle, whereas the new catalogue contains 335 events identified over just four years, i.e. in less than half of the 25th solar cycle. Since solar cycle 25 has been more active than cycle 24 \cite{compar2425}, we can provide a quantitative estimate by comparing the numbers of flares that occurred during the two periods. Throughout the entire 24th solar cycle, 42,791 flares above C1.0 and 1,492 flares above M1.0 were recorded. Over the period considered in the present study during solar cycle 25, the corresponding numbers were 37,129 and 1,310, respectively. Comparing the numbers of flares above M1.0 alone gives a ratio of $1492/1310 \approx 1.14$, whereas the ratio of the numbers of identified oscillation events is $223/335 \approx 0.67$. Thus, the proposed method for detecting decaying coronal loop oscillations appears to be at least $1.14/0.67 \approx 1.7$ times more efficient than the manual approach, in which all flares are inspected and some events may be missed owing to the large volume of data to be examined and the human factor. In fact, the present study considers only flares occurring near the limb, of which there were just 385 above M1.0 during the period considered. Taking this into account increases the estimated efficiency of the method from 1.7 to 5.8.

It should be noted that we did not inspect the flares classified by the neural network as having no oscillations in order to search for false-negative events. However, the test results indicate that the number of false negatives is very low. Therefore, based on the test data, we may have missed approximately 50 events. This estimate is derived from the test results presented in Fig. \ref{ex_table}, but should not be regarded as precise because the algorithm's accuracy differs substantially between the test and real datasets.

The results of the statistical analysis confirmed the previous findings reported in \cite{nechaeva}: (a) a linear relationship between the oscillation period and coronal loop length; (b) a mean kink speed in the loops of $C_k = 1251 \pm 40$ km s$^{-1}$; and (c) a power-law relationship between the oscillation amplitude and quality factor, $A \sim Q^{-0.67 \pm 0.19}$, indicating the non-linear nature of oscillation damping.

In addition, we identified cases in which the oscillation period either increased (3.3\% of events) or decreased (9.3\% of events). These changes may be associated with either variations in the loop length, $L$, or changes in the kink speed (Equation \ref{eq2}), which in turn imply changes in either the magnetic field or the plasma density inside or outside the loop. For example, plasma evacuation from an active region during an LCE, observed in particular as coronal dimmings, may lead to a decrease in the plasma density outside the loop. A decrease in the oscillation period may indirectly indicate loop cooling \cite{mort_period}, whereas an increase may reflect changes in the internal loop density due, for example, to chromospheric evaporation, or variations in the magnetic field along the loop as a result of flare energy-release processes \cite{su_period}. Investigating this phenomenon is beyond the scope of the present study. However, we note that previous studies have attempted to identify changes in the periods of decayless loop oscillations in the context of flare precursors \cite{prec}.

Overall, the neural-network-based method for automatically detecting the presence of oscillations using ResNet-18 has shown promising results, although it remains sensitive to image artefacts and noise. This is the first iteration of the algorithm, and further work should focus on developing methods to reduce noise and identify artefacts at the preprocessing stage, as these affect the accuracy of the results. Nevertheless, even in its current form, the use of ResNet-18 significantly reduces the volume of data requiring manual inspection, which still appears to be necessary. In addition to improving detection accuracy, future work could involve developing a module for the automatic tracing of coronal loops themselves and incorporating multi-wavelength observations to investigate the drivers (triggering mechanisms) of the oscillations.

\section{ACKNOWLEDGMENTS}

We would like to thank the AIA/SDO instrument team for free access to the observation data and software for processing and analysis. We are grateful to the NOAA and XRT/Hinode teams for the solar flare information, as well as to the compilers of the SOHO LASCO CME Catalog. We thank MIPT student A.V. Iarenkov for information on the number of solar flares in cycles 24 and 25. We also thank the anonymous reviewer for helpful comments that helped improve this work. The work was supported by the state assignment, topic PLASMA.

% Now we need a bibliography:

%\pagebreak
\clearpage
\onecolumn

\begin{landscape}
\begin{longtable}[p]{|c|c|c|c|c|c|c|c|c|c|}
\caption{The final catalogue of decaying kink oscillations of coronal loops from 05/29/2020 to 06/21/2024. The catalogue contains information about the flare associated with the oscillation (the start time of the flare and its class are indicated), the loop number (LN), the start time of the oscillations relative to the f lare $\delta t$, coordinates of the slit studied and oscillation characteristics: visible amplitude $A$, period $P$, decay time $\tau$, loop length $L$, as well as the number of observed oscillation cycles (OOC) and the nature of the oscillation period behaviour (OPB).} \\
\hline
Associated flare / class & LN & $\delta t$, [min] & Slit coordinates, [arcsec] & $A$, [Mm] & $P$, [min] & $\tau$, [min] & $L$, [Mm] & OOC & OPB \\
\hline 
\endfirsthead 

\hline 
Associated flare / class & LN & $\delta t$, [min] & Slit coordinates, [arcsec] & $A$, [Mm] & $P$, [min] & $\tau$, [min] & $L$, [Mm] & OOC & OPB \\
\hline
\endhead 

 \hline 
 \endfoot 

 \hline 
 \endlastfoot 

SOL2020-05-29T07:13 / M1.1 & 1 & 8 & (-893; 498), (-872; 552) & 7.14 $\pm$ 0.60 & 4.31 $\pm$ 0.26 & 4.97 $\pm$ 1.55 & 162.4 & 5 & 0\\
SOL2020-05-29T07:13 / M1.1 & 2 & 8 & (-825; 551), (-821; 596) & 4.43 $\pm$ 0.12 & 2.68 $\pm$ 0.07 & 10.87 $\pm$ 4.42 & 137.1 & 8 & 0\\
SOL2020-05-29T10:41 / C9.3 & 1 & 7 & (-909; 556), (-916; 502) & 10.25 $\pm$ 1.36 & 9.88$\pm$ 0.82 & 11.03 $\pm$ 3.61 & 248.3 & 3 & +1\\
SOL2020-05-29T10:41 / C9.3 & 2 & 7 & (-855; 560), (-891; 594) & 5.37 $\pm$ 0.22 & 3.75 $\pm$ 0.21 & -- & 195.7 & 4 & 0\\
SOL2020-05-29T10:41 / C9.3 & 3 & 7 & (-844; 641), (-903; 690) & 14.08 $\pm$ 0.84 & 13.31 $\pm$ 1.25 & -- & 309.9 & 4 & 0\\
SOL2021-05-07T18:43 / M3.9 & 1 & 11 & (-996; 289), (-982; 347) & 5.93 $\pm$ 0.51 & 2.47 $\pm$ 0.08 & -- & 213.3 & 4 & 0\\
SOL2021-05-07T18:43 / M3.9 & 2 & 11 & (-1052; 327), (-1047; 406) & 9.01 $\pm$ 0.21 & 5.73 $\pm$ 0.31 & -- & 329.6 & 3 & 0\\
SOL2021-06-09T08:44 / C3.7 & 1 & 10 & (877; 446), (937; 490) & 4.04 $\pm$ 0.71 & 5.40 $\pm$ 0.52 & -- & 137.8 & 3 & 0\\
\end{longtable}
\pagebreak
\end{landscape}

%\begin{landscape}
\begin{longtable}[p]{|c|c|c|c|c|c|c|}
\caption{Additional CME information for the catalogue. For each flare, the parameters of the associated CME are provided: the CME onset time relative to the flare onset, $\Delta t$; the linear speed, $v$; the non-linear speed at the highest observed point, $v_2$; the acceleration, $a$; and the minimum, $r_1$, and maximum, $r_2$, heights at which the CME was observed by LASCO, expressed in solar radii.} \\
\hline
Associated flare / class & $\Delta t$, [min] & $v$, [km/s] & $v_2$, [km/s] & $a$, [m/s$^2$] & $r_1, [R_\odot]$ & $r_2, [R_\odot]$  \\
\hline 
\endfirsthead 

\hline 
Associated flare / class & $\Delta t$, [min] & $v$, [km/s] & $v_2$, [km/s] & $a$, [m/s$^2$] & $r_1, [R_s]$ & $r_2, [R_s]$  \\
\hline
\endhead 

 \hline 
 \endfoot 

 \hline 
 \endlastfoot 

SOL2020-05-29T07:13 / M1.1 & 47 & 337 & 301 & -13.2 & 3.14 & 5.76  \\
SOL2020-05-29T10:41 / C9.3 & 43 & 347 & 288 & -21.9 & 3.16 & 5.85 \\
SOL2021-05-07T18:43 / M3.9 & 41 & 754 & 647 & -10.0 & 3.33 & 26.39  \\
SOL2021-06-09T08:44 / C3.7 & 52 & 436 & 643 & 99.4 & 2.73 & 5.35  \\
SOL2021-06-23T06:43 / C3.4 & 41 & 491 & 335 & -12.1 & 2.74 & 20.13  \\
SOL2021-07-03T02:14 / C5.7 & 58 & 360 & 395 & 3.3 & 2.77 & 13.58   \\
SOL2021-07-03T07:04 / M2.7 & 32 & 426 & 435 & 2.6 & 2.51 & 6.73   \\
SOL2021-07-03T14:18 / X1.5 & 30 & 455 & 466 & 0.9 & 2.69 & 19.84   \\
\end{longtable}
\pagebreak
%\end{landscape}

% Your document ends here!
\end{document}